# Extraterrestrial Silence within 100 Light-Years Despite Earth’s Detectable Biosphere

**Geoffrey W. Marcy[1]**

*[1]Center for Space Laser Awareness, 3388 Petaluma Hill Road, Santa Rosa, California 95404, USA*

Correspondence: geoff.bnb@gmail.com

## Abstract

We present quantitative evidence that communicative civilizations within 100 light-years of Earth are unlikely to exist. Any advanced civilization in this volume could detect Earth’s biosignatures, oceans and continents using their spaceborne telescopes. Aware of life on Earth, a civilization motivated to communicate could direct a narrow radio or laser beacon towards us in an effort to make contact. We compute their flux densities. Beacons powered at merely tens of megawatts would have been detected by both SETI searches and normal astronomy surveys that span all wavelengths from radio waves to gamma rays. These surveys discovered numerous unexpected phenomena such as quasars, pulsars, and fast radio bursts—but no extraterrestrial beams. Likewise, our spectroscopy of nearby stars has revealed no laser beacons despite their detectability. These null results argue against nearby civilizations that transmit persistent Earth-directed beacons. Nearby civilizations could also have dispatched robotic probes to the Earth. None has been found. However, any such probes smaller than a few metres would remain blurred and unidentified as non-human.

## 1. Introduction

Since 1959, searches for extraterrestrial intelligence (SETI) have employed large telescopes to seek beacons transmitted as narrowband radio signals or laser pulses [1–4]. These searches use high-resolution spectrometers, modern computational power, and increasingly sophisticated analysis methods [5–13]. Theoretical models envisage Galactic networks of radio and laser links, repeaters and robotic probes [14, 15]. Despite surveying over a million stars, all SETI efforts, especially the ten-year Breakthrough Listen programme, reported no confirmed radio or optical signal from ETI [5, 8, 10, 12, 13, 16, 17].

The non-detections constrain the space density and properties of communicative ETI [18] and sharpen the question commonly called the Fermi paradox [19]. Nearby ETI equipped with advanced space telescopes could have detected oxygen in Earth’s atmosphere hundreds of millions of years ago and been motivated to investigate further [20]. We therefore treat the region within 100 light-years (ly) as a special bounded observational laboratory. We test a model that contains communicative ETI who possess telescopes, transmitters and lasers only 2–10 times more capable than technologies operating or planned on Earth, and that they direct persistent or frequently repeated beacons towards a biologically interesting planet, notably Earth.

## 2. Earth as an inhabited planet is detectable by ETI

A civilization within 100 ly could build space telescopes capable of detecting biosignatures on exoplanets. Current human concepts illustrate the relevant technology: the Habitable Worlds Observatory and the Large

Interferometer for Exoplanets (LIFE) follow earlier studies of the Terrestrial Planet Finder and Darwin [21]. LIFE would use multiple collecting mirrors separated by as much as 0.6 km to suppress the light from the host star and characterize orbiting planets [22, 23]. Such instruments would obtain atmospheric spectra sensitive to biosignatures such as $O_2$, $O_3$, $CH_4$, $H_2O$, $NO_2$ and phosphine.

An ETI interferometer with a modest 1-km baseline operating at 10 μm would have a nominal angular resolution of about 0.002 arcsec. Earth’s maximum separation from the Sun is approximately 0.033 arcsec when viewed from 100 ly, so the two could be resolved. An ETI survey of the approximately 1,400 F8–M2 main-sequence stars within 100 ly could identify Earth’s oxygen-rich atmosphere. It would also detect glints of sunlight that come and go as the planet rotates revealing oceans and continents, vital for technological life on Earth [24, 25]. These observations would identify Earth as life-bearing, suitable for technological species, and hence a compelling target for further investigation. See Fig. A.2 and Appendix A.2.

The investigation by any communicative ETI could include sending an inexpensive, persistent beacon toward Earth, such as a narrow radio or laser beacon. We show below that beacons with megawatt-level power directed at Earth would have likely been detected by our telescopes.

## 3. Radio beacons from ETI: detectable by SETI and all-sky surveys

We model a directed radio transmitter by scaling technologies already developed or proposed on Earth. The AN/FPS-85 radar is a 5,184-element phased array that radiates a peak power of 32 MW at 442 MHz. The proposed next-generation Very Large Array has an internal baseline of approximately 1,000 km, whereas the Square Kilometre Array extends to approximately 150 km. These systems motivate a benchmark ETI transmitter having a radiated power of $P = 32$ MW and a coherent baseline of $b = 1{,}000$ km.

For transmission frequency $\nu$, the beam width is $\theta = \lambda/b$, the gain is $G = (\pi b/\lambda)^2$ and the equivalent isotropic radiated power is $EIRP = PG$. These equations assume 100% antenna efficiency, but actual power will be less. Table 1 gives the resulting properties for radio frequencies of 10 MHz to 100 GHz. At 1 GHz, the beam footprint at Earth is 2.31 au in diameter and the flux density is $1.1 \times 10^{10}$ Jy in a 3-Hz channel, for a distance of 100 ly. If the power is distributed over 0.3 GHz, the flux density is 113 Jy. Both are well above representative survey thresholds, as we show below. A phased array can also synthesize multiple beams, allowing a transmitter to address several biologically interesting planets.

**Table 1.**

Radio-beacon flux densities, $S_\nu$, in Janskys, at Earth predicted from extraterrestrial civilizations 100 ly away. These radio fluxes are more intense than the detection thresholds of modern radio surveys, thus constituting non-detections of civilizations. The prediction assumes ETI use a 32-MW coherent transmitter, a 1,000-km baseline and a distance of 100 ly. The final two columns are for emitted bandwidths of 3 Hz and 0.3 times the central frequency, respectively. The fluxes assume 100% antenna efficiency.

| Frequency | Beam width (arcsec) | EIRP (W) | Footprint (au) | Sν in 3 Hz (Jy) | Sν in 0.3ν (Jy) |
| --- | --- | --- | --- | --- | --- |
| 10 MHz | 7.54 | $3.5 \times 10^{17}$ | 230.66 | $1.1 \times 10^{6}$ | 1.13 |
| 100 MHz | 0.754 | $3.5 \times 10^{19}$ | 23.07 | $1.1 \times 10^{8}$ | 11.34 |
| 1 GHz | 0.075 | $3.5 \times 10^{21}$ | 2.31 | $1.1 \times 10^{10}$ | 113.4 |
| 10 GHz | 0.0075 | $3.5 \times 10^{23}$ | 0.23 | $1.1 \times 10^{12}$ | 1,134 |
| 100 GHz | 0.0008 | $3.5 \times 10^{25}$ | 0.02 | $1.1 \times 10^{14}$ | 11,344 |

## 3.1. Targeted radio SETI searches

Targeted radio SETI has concentrated on nearby stars at frequencies of approximately 0.1–20 GHz, commonly with 1–3-Hz spectral resolution [5, 9, 26]. Breakthrough Listen observed about 1,700 nearby stars with the Green Bank and Parkes telescopes across several bands between 1.1 and 11.2 GHz. Its target lists include nearly all F-, G-, K- and early M-type stars within 100 ly [26, 27]. No signal was confirmed above a representative threshold of about 9 Jy in a 3-Hz channel.

Independent searches provide complementary frequency and sky coverage. The UCLA programme used the Green Bank Telescope to search nearby stars at 1.15–1.73 GHz with a threshold near 4 Jy [9]. Searches with the Sardinia Radio Telescope, Arecibo, FAST and the Green Bank Telescope obtained thresholds of roughly 7–25 Jy for samples that included nearby stars [6, 7, 16]. Observations of transiting TESS systems and other target lists likewise yielded no confirmed signal [28]. Figure 1 summarizes the frequency ranges and approximate target counts of representative programmes.

Within the observed bands and epochs, these thresholds are many orders of magnitude below the approximately $10^8$–$10^{12}$ Jy predicted at 100 ly for the narrowband benchmark in Table 1. The combined surveys therefore constitute a strong non-detection of persistent and high-cadence radio beacons from the local F8 to M2 stars, which are most likely to have a viable habitable zone. Signals outside the observed bands or with large frequency drift rates are less constrained. See Appendix A.4 and Table A.1 for the 500-ly benchmark.

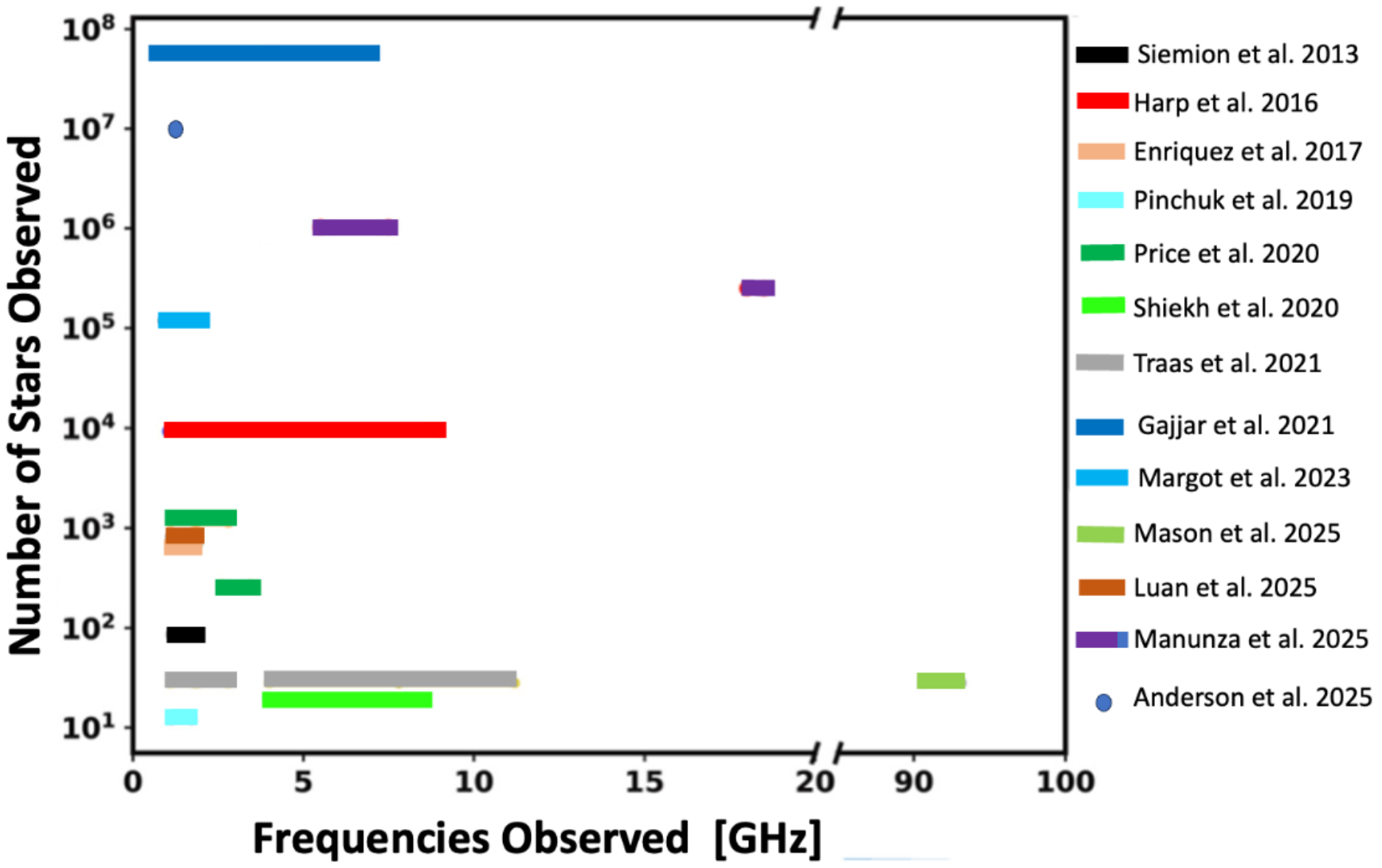

**Fig. 1.** Frequency coverage and approximate target counts of representative radio SETI surveys. Horizontal bars show the observed frequency ranges; the vertical axis gives the approximate number of stars observed at all distances. Typical flux-density thresholds were 5–20 Jy at a frequency resolution near 3 Hz. Coverage is extensive from 1 to 10 GHz but sparse outside this range.

### 3.2. All-sky radio surveys

Conventional radio surveys complement targeted SETI by repeatedly imaging large fractions of the sky. Surveys such as GLEAM, LoTSS, NVSS, FIRST and VLASS reach sensitivities from approximately 0.1 to 20 mJy (Table 2). A narrow signal is diluted when averaged over the broad effective bandwidth of a continuum image, so Column 6 of Table 1 gives the conservative flux density after dilution over 30% of the central frequency. The predicted values remain 11–1,134 Jy from 100 MHz to 10 GHz.

VLASS, for example, covers 33,885 $deg^2$ north of declination $-40°$ at 2–4 GHz with a detection threshold below 1 mJy [29]. In addition, nearby FGKM stars rarely reach 100 mJy even during large radio flares [30]. A persistent source of many Janskys coincident with a nearby main-sequence star would therefore be conspicuous and would prompt follow-up observations. No such source has been identified, including technological. The detectability of ETI beacons in normal astronomy surveys arises from the short distance and the narrow beam aimed specifically at Earth.

**Table 2.**

Representative wide-field radio surveys. Detection limits are the approximate values adopted in the analysis.

| Survey | Frequency (GHz) | Detection limit (mJy) | Resolution | Sky coverage |
| --- | --- | --- | --- | --- |
| GLEAM (MWA) | 0.072–0.23 | 20 | 2 arcmin | Southern sky |
| LoTSS (LOFAR) | 0.12–0.168 | 0.1 | 6 arcsec | 5,700 $deg^2$ |
| TGSS ADR1 (GMRT) | 0.15 | 3.5 | 25 arcsec | Dec. > −53° |
| WENSS (Westerbork) | 0.325 | 3.5 | 54 arcsec | Dec. > +28° |
| SUMSS (Molonglo) | 0.843 | 2 | 45 arcsec | Dec. < −30° |
| NVSS (VLA) | 1.4 | 0.45 | 45 arcsec | Dec. > −40° |
| FIRST (VLA) | 1.4 | 0.15 | 5 arcsec | 10,000 $deg^2$ |
| VLASS (VLA) | 3.0 | 0.12 | 2.5 arcsec | Dec. > −40° |

## 4. Laser beacons from ETI: detectable by optical and panchromatic searches

For an optical counterpart, we adopt a 32-MW laser at 500 nm launched through a diffraction-limited 10-m aperture [31, 32]. Its beam opening angle is approximately 0.025 arcsec, making a footprint at 100 ly of about 0.8 au in diameter. The resulting photon flux at Earth is approximately 7,700 photons $m^{-2}$ $s^{-1}$. Against a Sun-like stellar spectrum, such a continuous monochromatic signal would appear as a strong emission line; the line-to-continuum ratio is independent of distance as the transmitter and host star are unresolved.

High-resolution spectra of more than 6,000 nearby FGKM stars obtained with the Keck telescope include essentially all such stars within 100 ly north of −35° declination. A dedicated analysis found no laser line [31]. Other spectroscopic searches and optical-pulse experiments also reported no technological laser signal [8, 33–36]. Historical objective-prism and stellar-classification surveys examined hundreds of thousands of spectra and carefully recorded unusual emission features [37, 38]. Their heterogeneous sensitivity precludes a single quantitative limit, but they add a century of incidental optical SETI. Fig. A.3 illustrates a synthetic laser emission feature.

Infrared and ultraviolet surveys provide still broader wavelength coverage. The 2MASS catalogue contains 471 million near-infrared sources, including infrared-excess objects subsequently explained by dust, brown dwarfs or background galaxies [39]. WISE and related catalogues have also been searched for waste heat, without a confirmed Dyson-sphere detection [40]. Ultraviolet and higher-energy surveys have similarly uncovered many unexpected natural sources, but no established technological emitter.

## 5. Robotic ETI probes orbiting Earth

Nearby ETI could also dispatch small robotic probes using nuclear-pulse propulsion or light sails at a few per cent of the speed of light [20, 41, 42]. A probe travelling at 0.03c would cross 100 ly in about 3,300 years and could be placed in a long-lived orbit around Earth, requiring modest station-keeping. Military and civilian surveillance systems routinely detect orbiting resident space objects, but detection does not establish origin. At altitudes of 10,000–40,000 km, a probe only a few metres across would remain unresolved in diffraction-limited radar or optical imaging. It could therefore be catalogued as an ordinary object without being recognized as non-human. This limitation distinguishes the strong electromagnetic constraints on ETI beacons from the poor constraints on orbiting ETI probes. See Appendix A.3.

## 6. Detecting ETI 50 ly to 500 ly Away

The detectability of extraterrestrial intelligence within 100 ly is enhanced over the rest of the Milky Way Galaxy for several reasons. Within 100 ly of Earth, extraterrestrial civilizations could easily detect multiple signs of life on Earth using their modest spaceborne telescopes. The mere 1,400 nearby stars of spectral types F8–M2 within 100 ly constitute a manageable sample for systematic surveys, allowing both them and us to search for evidence of one another. Having identified biosignatures on Earth and perhaps other nearby planets, an extraterrestrial civilization could concentrate its investigations on that small number of promising planetary systems, perhaps fewer than 10, directing high-duty-cycle beacons toward them and dispatching spacecraft.

More impressively, within 50 ly any communicative civilizations could detect the city lights on the dark side of Earth. Additionally, ETI within 50 ly could have detected human technology directly. Their large interferometers or earlier robotic probes could have recorded Earth’s cities and monumental structures more than 2,000 years ago. Also, any civilization within 50 ly could have detected atmospheric products of industrial activity such as greenhouse gases. Such ETI could have responded with a signal that reached Earth during the twentieth century. ETI’s knowledge of an emerging technological species would provide an additional motivation for a communicative civilization to transmit direct beacons here. Such beams would have already arrived. But, again, we don’t see such beacons, which constitutes even stronger evidence against such civilizations within 50 ly. The lack of any signals bodes ill for their existence within 50 ly.

Beyond 100 ly, the random motion of stars brings many of them within 100-ly of Earth over time. During the ~500 Myr of Earth’s oxygenation, the velocity dispersion of stars of 48 km $s^{-1}$ [43] brought roughly 500,000 Sun-like stars within 100-ly of Earth. Any communicative ETI among those 500,000 stars could have detected the biosphere of Earth and informed neighboring civilizations that Earth is biologically active. Thus, if the Milky Way contains civilizations separated by ~500 ly of each other, the news of biology on Earth would exist in their collective data-base. Any such civilizations wishing to make contact could direct beacons or probes to Earth. The non-detections of them with our all-sky surveys argues against the entire model. See Appendix A.6.

## 7. Summary

The laboratory within 100 light years of Earth offers special properties that enhance the visibility of any other civilizations wishing to make contact. Their proximity allows them to detect life on Earth and then to transmit a persistent, easily detectable beacon toward us. Beacons with a power of just tens of megawatts *at any wavelength* could have been easily detected by astronomy surveys, including both explicit SETI and normal astrophysics all-sky surveys. *The harsh reality is that the non-detections to date of any such beacons, radio or laser, conflicts with the notion of civilizations within 100 ly that wish to make contact.*

Grimaldi reached similar conclusions using a different Bayesian framework [44]. His model shows that even a few technoemissions detectable today within approximately 1,000 ly would imply an implausibly large number of contacts missed during 65 years of SETI, unless emitters are extraordinarily long-lived or searches extend to several thousand light-years. In support, the predictions here of the radio and laser fluxes from plausible transmitters within 100 ly compares them with actual astronomical sensitivity limits, showing the value of the non-detections.

The model in this paper does not apply to civilizations that are uninterested in contact, deliberately conceal themselves, follow a non-intervention policy, use carriers undetectable by present instruments or that transmit only rarely [45]. This paper also says little about advanced life in the entire Milky Way Galaxy that is 100,000 times larger in volume.

The key reality is that both SETI and conventional astrophysics surveys have provided *a panchromatic non-detection of persistent benchmark beacons* from within 100 ly. This nondetection lowers the probability of any communicative civilizations within 100 ly.

Small extraterrestrial probes remain an important prospect because present space-domain-awareness surveys can detect an extraterrestrial object in a high stable orbit, such as geosynchronous orbit. But those surveys typically do not provide the resolving power to detect details that might identify an extraterrestrial probe as definitely non-human. High-resolution imaging of objects in high Earth orbit would therefore provide a vital and complementary test of nearby extraterrestrial civilizations.

## Data availability

No new observational data were generated or analysed in this study. The numerical results in Tables 1 and A.1 follow directly from the equations and parameters stated in the Appendices A and B.

## Code availability

No major analysis code was used. The author wrote modest code to compute flux densities and photon fluxes. The calculations can be reproduced directly from the equations and parameters provided in the manuscript.

## Acknowledgements

We thank Yuri Milner for support. We also thank the Breakthrough Listen team for 10 years of extraordinarily robust and careful SETI observations at radio and optical wavelengths. This work benefited from extensive conversations with Ben Zuckerman and John Gertz. The manuscript also benefited from communications with Franklin Antonio, Claudio Grimaldi, Dan Werthimer, Paul Horowitz, Jean-Luc Margot, Brian Hill, Jacob Bouchard, Susan Kegley, Hasan Bahcivan and Zoubida Ahmane. This work benefited from support from Space Laser Awareness, a 501(c)(3) organization. The paper is indebted to Michael Hart’s seminal paper “An Explanation for the Absence of Extraterrestrials on Earth” (1975) and to Ben Zuckerman’s essay “Why SETI Will Fail”, published in Mercury (2002).

## Funding

This work would not have been possible without support from Yuri Milner .

## Author contributions

G.W.M. performed the writing and calculations and developed the conclusions.

## Declaration of competing interest

The author declares no competing interests.

## Declaration of generative AI and AI-assisted technologies in the writing process

The author wrote the entire manuscript. OpenAI ChatGPT was used to assist with language editing. The author reviewed the resulting text and remains responsible for all scientific claims, calculations and citations.

# Appendix A. Conditional constraints on continuous technosignatures within 100 light-years

## A.1. Scope of the local census

The manuscript refers to the approximately 1,418 “Sun-like” stars, i.e. stars with spectral types F8 to M2, within 100 ly. Fig. A.1 shows the stars within 100 ly, and a mock beacon toward Earth coming from the outskirts.

## A.2. Detectability of Earth

The angular-resolution of the ETI spaceborne infrared interferometer is roughly $\lambda/b$ (rad) showing that Earth and Sun can be geometrically separated by a kilometre-class 10-μm interferometer from 100 ly. See a sketch in Fig. A.2. A credible yield detectability of Earth’s oxygen requires collecting area, exozodiacal suppression, detector noise, spectral resolution and integration time. We presume advanced civilizations can solve those issues. Atmospheric oxygen has not remained at its modern abundance for the entire oxygenated history. The ETI interferometer could detect Earth’s oxygen only if built to overcome these issues.

## A.3. Probe-search completeness

A probe travelling at 0.03c would traverse 100 ly in 3,300 years, neglecting acceleration and deceleration. Long residence times are possible in some orbital niches, but stability cannot be asserted from altitude alone. Some small, occasional station-keeping would likely be needed. Lunar and solar perturbations, area-to-mass ratio, radiation pressure and station-keeping matter. Existing catalogues of satellites orbiting in high Earth orbits (MEO or GEO) do not include a complete size-limited survey of all of them. More importantly, the resolution of a few meters does not provide a reliable classifier of origin, i.e. structural details demonstrating a non-human construction. A defensible search for ETI probes must achieve sub-meter spatial resolution to identify unprecedented technology.

## A.4. Radio survey details and extension to 500 light-years

Dedicated SETI data are typically channelized in frequency intervals of a few Hz, allowing a search for narrowband lines and frequency drift. Continuum catalogues effectively average over millions of such channels to improve sensitivity to broadband sources. A line with integrated flux $F_{line}$ contributes approximately $F_{line}/B_{eff}$ to a continuum image of effective bandwidth $B_{eff}$. Consequently, a narrow beacon can be extraordinarily bright in a 3-Hz SETI channel yet much fainter in a GHz-wide continuum product. *The importance of Table 1 is that ETI within 100 ly can easily transmit single-frequency beacons to Earth that exceed the milliJansky detection thresholds of broadband receivers used in general all-sky radio surveys.*

Table A.1 applies the same model transmitter, but computed for extraterrestrial beacons sent from a distance, $d = 500$ ly. Flux densities scale as $d^{-2}$ and footprint diameters as $d$.

Table A.1. Benchmark radio-beacon parameters at 500 ly. Assumptions are identical to Table 1. Footprint diameter scales as distance from beacon to Earth, d, and flux density, $S_ν$, scales as $d^{-2}$.

| Frequency | Beam width (arcsec) | EIRP (W) | Footprint (au) | Sν in 3 Hz (Jy) | Sν in 0.3ν (Jy) |
| --- | --- | --- | --- | --- | --- |
| 10 MHz | 7.5441 | $3.5 \times 10^{17}$ | 1,153.32 | $4.5 \times 10^{4}$ | 0.05 |
| 100 MHz | 0.7544 | $3.5 \times 10^{19}$ | 115.33 | $4.5 \times 10^{6}$ | 0.45 |
| 1 GHz | 0.0754 | $3.5 \times 10^{21}$ | 11.53 | $4.5 \times 10^{8}$ | 4.54 |
| 10 GHz | 0.0075 | $3.5 \times 10^{23}$ | 1.15 | $4.5 \times 10^{10}$ | 45.38 |
| 100 GHz | 0.0008 | $3.5 \times 10^{25}$ | 0.12 | $4.5 \times 10^{12}$ | 453.79 |

## A.5. Optical survey details

A continuous narrow laser line can be found in stellar spectroscopy when it falls within the recorded wavelength range and exceeds the local detection threshold. Pulsed searches probe a short time domain. Historical objective-prism catalogues and star-by-star spectroscopy provide useful detectability of anomalies, notably emission lines at unprecedented wavelengths. Spectroscopic dispersion and resolution vary substantially in these surveys, but repeated optical and near-IR spectroscopy has been done for all stars within 100 ly. The non-detections in the extensive spectroscopy surveys support the argument that continuous-wave and high-cadence pulsed laser beacons must be rare among stars within 100 ly.

## A.6. Interpreting stellar encounters

Roughly 500,000 Sun-like systems passed within 100 ly during 500 Myr of Earth’s oxygenation. This flow of Sun-like stars near the Earth follows directly from the known velocity dispersion of such stars in the Solar neighborhood, including their measured velocity vectors. This estimate of 500,000 Sun-like stars is statistical, containing an uncertainty of a factor of two. Nonetheless hundreds of thousands of Sun-like stars passed within 100 ly of Earth during the past 500 Myr while its atmosphere was remarkably oxygenated.

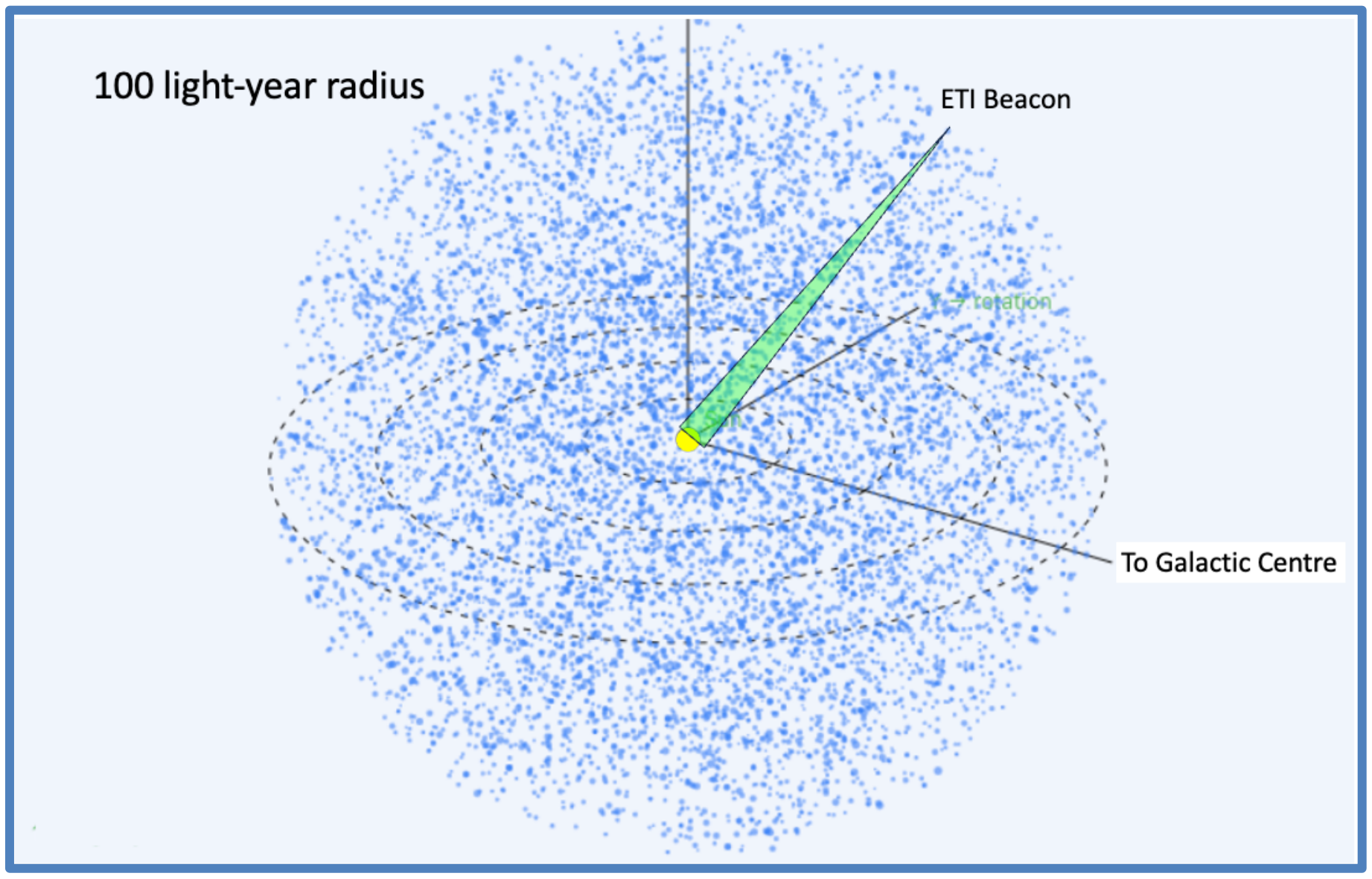

Fig. A.1. Schematic sky projection of nearby stars within 100 ly, and a hypothetical directed beacon. The location of stars was drawn from the Gaia catalog (DR3). It contains 1418 Sun-like stars, with spectral types F8 – M2.

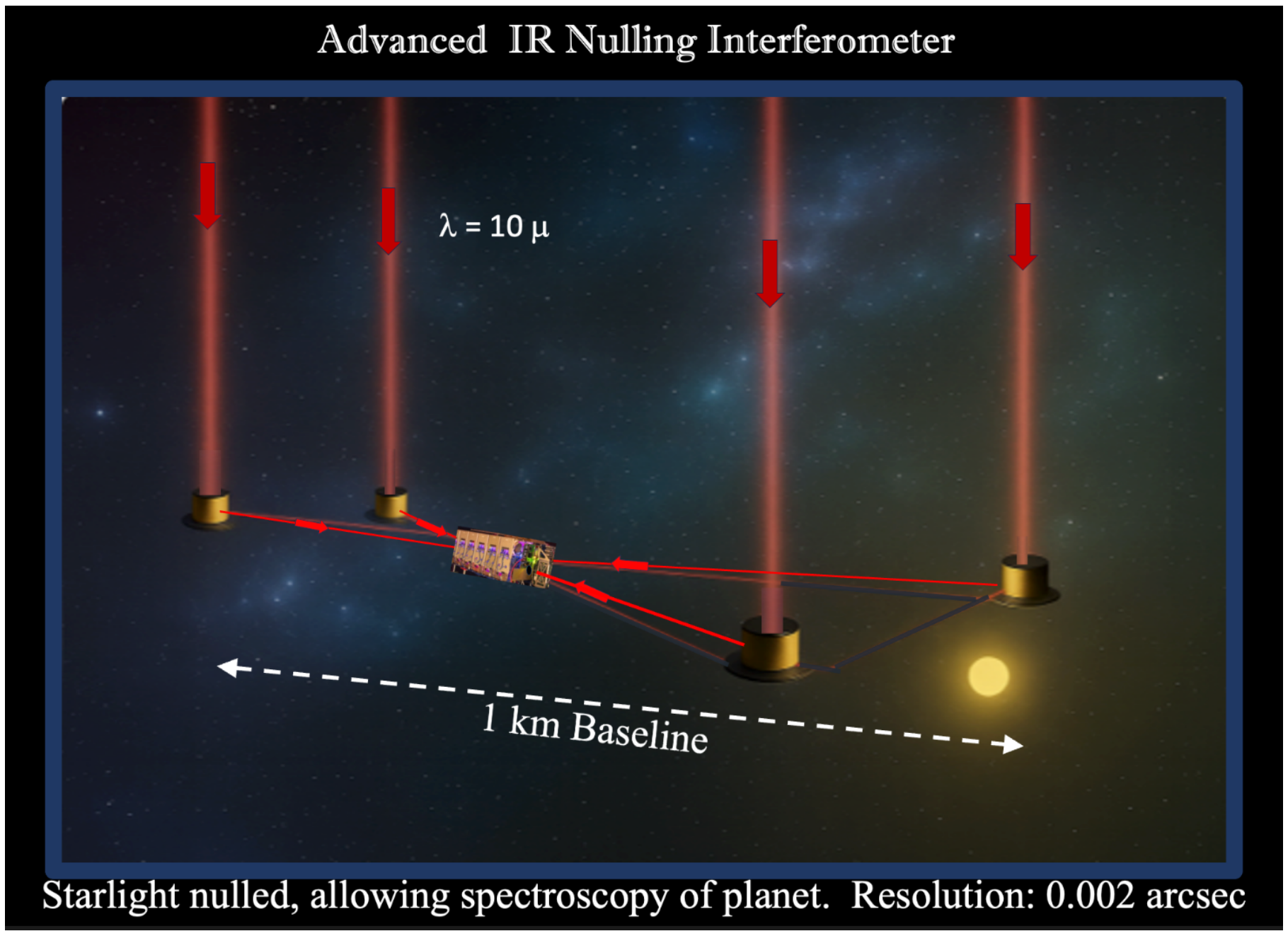

Fig. A.2. Schematic of an infrared nulling Interferometer used by advanced civilizations. It has four collecting mirrors and a central collector to gather the interference fringes. The baseline is 1 km, operating at a wavelength of 10 μm. Its resolution is 0.002 arcsec. Advanced civilizations could use such an interferometer to detect the Earth and obtain spectra of its atmosphere, detect biosignatures such as molecular oxygen. The image is only illustrative, but similar to the Terrestrial Planet Finder and the Large Interferometer for Exoplanets (LIFE).

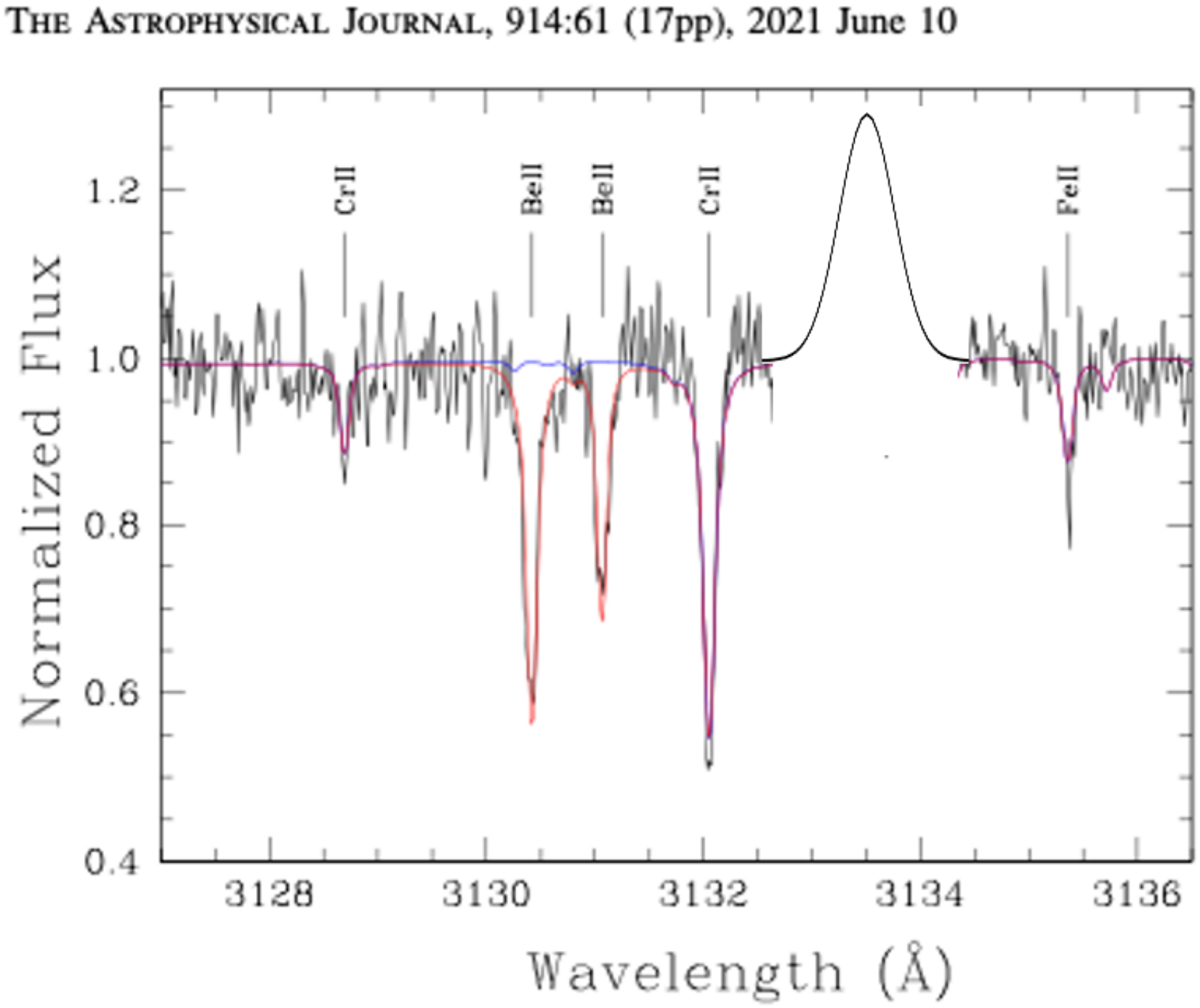

Fig. A.3. Illustration of a synthetic emission feature from a mock high-power laser from an extraterrestrial civilization, added to a published stellar spectrum. High-power lasers emit non-monochromatic light, i.e. with finite wavelength width as shown. The added emission line demonstrates the visibility of laser beacons in normal astrophysics work but obviously is not an injection–recovery sensitivity test. Adapted from Klein et al. [46].

# Appendix B. Technical Details

## B.1. Definition of the local stellar sample

We define “solar-type” stars for this study as main-sequence objects with effective temperatures of 3,500–6,250 K (approximately M2–F8), masses of about 0.4–1.25 $M_\odot$ and $\log g = 3.0–5.0$. The Gaia DR3 selection used in the supplied analysis contains 1,418 such stars within 100 ly. Fig. A.1 illustrates the local stellar sample.

## B.2. Radio-transmitter calculation

For frequency $\nu$ and $\lambda = c/\nu$, the beam width is $\theta = \lambda/b$, the gain is $G = (\pi b/\lambda)^2$, the effective isotropic radiated power is $EIRP = PG$ and flux density is $S_\nu = EIRP/(4\pi d^2 \Delta\nu)$, with $P = 32$ MW, $b = 1,000$ km and $d = 100$ ly. The footprint diameter is $\theta d$. Table 1 evaluates $\Delta\nu = 3$ Hz and $\Delta\nu = 0.3\nu$. Values pertain to an ideal coherent array and can be scaled directly with power, bandwidth and distance.

## B.3. Optical-transmitter calculation

For wavelength $\lambda = 500$ nm and aperture $D = 10$ m, the full Airy-disc angle is $\theta = 2.44\lambda/D$. The photon rate is $P/(hc/\lambda)$, and the photon surface flux is obtained by dividing this rate by the footprint area at 100 ly. The benchmark uses $P = 32$ MW as with the model radio transmitter. The laser emission competing with the stellar spectrum has high signal-to-noise ratio for high and medium resolution spectra, $R > 5000$, and depends on temporal duty cycle.

### B.4. Survey comparison

Published target counts, frequency or wavelength intervals and representative detection thresholds were compiled for the surveys cited in the text. Overlapping target lists and epochs were not treated as independent statistical trials. The analysis therefore compares benchmark fluxes with reported thresholds rather than deriving a formal population posterior.